\documentclass[a4paper]{article}

\usepackage[utf8]{inputenc}  
\usepackage[T1]{fontenc}
\usepackage{palatino}
\usepackage{graphicx}
\usepackage[margin=1in, top=1in, bottom=1in]{geometry}
\usepackage{comment}
\usepackage{pifont}

\usepackage{xcolor}
\definecolor{modification}{rgb}{0, 0, 0}

\usepackage{amsmath, amsthm, mathtools} 
\usepackage{thmtools}
\usepackage{thm-restate}
\usepackage{amssymb, amsfonts}
\usepackage[final]{hyperref} 
\usepackage{xspace} 
\usepackage{xcolor} 

\hypersetup{colorlinks=true,
            allcolors=blue,
            citecolor=blue!75!black
            }

\usepackage[obeyDraft, textsize=small, colorinlistoftodos]{todonotes}
\usepackage{qcircuit}
\usepackage{adjustbox}
\usepackage{multirow}
\usepackage[figuresright]{rotating}

\usepackage{mathrsfs} 
\usepackage{bbm} 
\usepackage{url}

\usepackage[eprint,          
            doi=false,
            url=false,
            backend = biber,
            sorting = none,
            maxnames=10,     
            giveninits=true, 
            safeinputenc,     
           style = phys,
           isbn = false,
           date=year]{biblatex}
\theoremstyle{plain} 
\newtheorem{thm}{Theorem} 
\newtheorem{lem}{Lemma}

\newcounter{scount}[subsection] 

\theoremstyle{definition} 
\newtheorem{defn}{Definition} 
\theoremstyle{remark} 
\newtheorem*{rem*}{Remark} 

\global\long\def\ket#1{|#1\rangle}%
\global\long\def\kb#1#2{|#1\rangle\langle#2|}%
\global\long\def\norm#1{\Vert#1\Vert}%
\global\long\def\Hs{\mathcal{H}}%
\global\long\def\id{\mathbb{I}}%
\global\long\def\tr{\text{Tr}}%

\global\long\def\Luders{\text{L{\"u}ders }}

\global\long\def\urule{\omega}

\global\long\def\uruleA{\urule}

\global\long\def\uruleL{\urule^{\mathsf{L}}}
\global\long\def\uruleP{\urule^{\mathsf{P}}}

\definecolor{mycolour}{rgb}{0, 0, 0}
\definecolor{mycolour2}{rgb}{0, 0, 0}
\definecolor{red}{rgb}{255, 0, 0}

\newcommand{\ignore}[1]{}

\title{Deriving the linearity of quantum instruments\\ from
operational constraints on local measurements}
\author{Vincenzo Fiorentino and Stefan Weigert\\
\small vincenzofior97@gmail.com, stefan.weigert@york.ac.uk }

\date{%
    \normalsize  Department of Mathematics, University of York, York YO10 5GH, United Kingdom\\[2ex]%
    December 2026
}

\begin{document}

\maketitle

\begin{abstract}
\ignore{Quantum instruments are collections of maps that describe both the state transformations induced by quantum measurements and the associated outcome probabilities. 
\emph{Linearity} of quantum instruments in quantum states ensures that it is neither possible to distinguish different preparations of the same mixed state nor to retrieve information about a state without disturbing it. Typically, the linearity of quantum instruments is \emph{assumed} from the outset when constructing frameworks of theories that go beyond quantum theory. We show that this assumption can be replaced by requiring that measurements be \emph{locally consistent}: product observables can be measured by either a single joint measurement or by (a protocol of) local measurements on subsystems.  In other words, a generalized state-update rule (respecting fundamental conditions such as no-signalling) that respects local consistency must be linear, thus giving rise to standard quantum instruments. This result is conceptually important since it replaces the mathematical requirement of linearity of instruments by a physically motivated, operational one.}

Quantum instruments must act \emph{linearly} on pre-measurement states: nonlinear state-update rules would allow one to determine how a mixed state had been prepared, or to extract information about a quantum state without disturbing it. When constructing foils of quantum theory, the linearity of instruments is typically \emph{assumed} from the outset. We replace this mathematical assumption by an \emph{operational} requirement. Physically reasonable measurements should be \emph{locally consistent}, i.e. product observables can be measured by either a single joint measurement or by (a protocol of) local measurements on subsystems. We show that, among all physically viable state-update rules that also respect fundamental conditions such as no-signalling, only \emph{linear} quantum instruments are compatible with local consistency.
\end{abstract}

\maketitle

\tableofcontents

\section{Introduction}

The unitary time evolution of states governed by Schrödinger's equation is interrupted whenever a quantum measurement takes place. This tension between deterministic dynamics and a probabilistic state-update \ignore{to an eigenstate of the operator representing the observed outcome}constitutes a core aspect of the ``measurement problem'' \cite{busch_quantum_1996, norsen_foundations_2017}. In the early 1930s, the state-update rule was introduced as a postulate by Dirac \cite{dirac_principles_1930} and von Neumann \cite{vonneumann_mathematische_1932}, with the currently used form stated by \Luders \cite{luders_uber_1950} in 1950. The non-classical features of quantum measurements\ignore{ expressed by Born's rule for outcome probabilities, along with the \Luders projection assigning post-measurement states, ensures that measurements constitute a valuable resource. This resource} enable novel communication protocols \cite{bennett_quantum_2014}, quantum teleportation \cite{bennett_teleporting_1993}, device-independent random number generators \cite{colbeck_quantum_2009}, and efficient measurement-based quantum computation \cite{briegel_measurement-based_2009}, for example. 

Modern formulations of quantum theory \cite{nielsen_quantum_2010, heinosaari_mathematical_2011}\ignore{give greater focus to applications in information theory and computing. They} describe quantum state-transformations---both deterministic and probabilistic---in terms of \ignore{the unifying notion of} \textit{quantum operations}. In this setting, the state transformations induced by measurements are described by collections of quantum operations known as \textit{quantum instruments} (see Sec.\ \ref{Sec: generalised update rules}). For each quantum observable, there are infinitely many compatible instruments that describe the operational effects of different strategies for measuring it \cite{heinosaari_mathematical_2011}. Importantly, all quantum instruments compatible with a given observable can be realised by post-processing its corresponding \Luders instrument \cite{heinosaari_mathematical_2011, hayashi_quantum_2017}. Thus, the \Luders state-update rule can be viewed as the fundamental behaviour underpinning all quantum measurement processes.

The main goal of this work is to derive the linearity of quantum instruments\ignore{, thereby characterising the full quantum instrument formalism,} from an intuitive operational assumption regarding \textit{local} measurements. The derivation is set  within the framework of \textit{generalised state-update theories} (GUTs), introduced in \cite{fiorentino_beyond_2026}. GUTs serve as foil theories \cite{chiribella_quantum_2016} that are identical to quantum theory in all respects except for the rule assigning post-measurement states. All GUTs are formulated in terms of Hilbert spaces and are equipped with the same sets of states and observables as standard quantum theory. Likewise, the tensor product governs system composition, time evolution is unitary, and outcome probabilities are given by Born's rule. 

In a GUT, post-measurement states are, however, not necessarily determined by the \Luders rule; instead, they are assigned by a \textit{generalised state-update rule} constrained by a set of operational consistency requirements such as no-signaling and the uniqueness of post-measurement states. Crucially, this framework allows for theories whose measurement dynamics, while operationally reasonable and mathematically consistent, are fundamentally non-quantum: their update rules are neither linear nor completely positive. Thus, they typically cannot be described in terms of quantum instruments \cite{fiorentino_quantum_2023}. This generality makes GUTs an ideal setting for isolating operational principles that uniquely characterise quantum measurements among  hypothetical alternatives.

We show that generalised state-update rules yield quantum instruments if and only if they satisfy \textit{local consistency}. This condition requires that a product observable $M_A \otimes M_B$ can be measured either ($i$) by a \textit{single} joint measurement on the composite system $AB$, or ($ii$) by a protocol involving \textit{two} separate local measurements on the individual subsystems $A$ and $B$, followed by classical communication. While trivially satisfied in standard quantum theory, local consistency does not hold universally for GUTs. Local consistency can, in fact, be understood as an operational pre-requisite of local tomography~\cite{hardy_quantum_2001}.

Rederiving quantum theory from more physical postulates is central to the \textit{reconstruction programme} of quantum theory \cite{hardy_quantum_2001, grinbaum2007reconstruction, chiribella_informational_2011,masanes_derivation_2011, jaeger2019information}. Foils such as generalised probabilistic theories (GPTs) \cite{barrett_information_2007, hardy_quantum_2001, janotta_generalized_2014} or ontological models \cite{spekkens_evidence_2007, bartlett_reconstruction_2012} have helped highlight unique structural properties of quantum theory. The justification of specific postulates includes those of time evolution \cite{gisin_weinbergs_1990, simon_no-signaling_2001, wilson_origin_2023}, Born's rule \cite{gleason_measures_1957, busch2003quantum, caves2004gleason, fiorentino_gleason_2026}, the tensor-product postulate \cite{carcassi_four_2021}, and the \Luders projection postulate \cite{fiorentino_beyond_2026, bell_moral_1966, herbut_derivation_1969}. Our work contributes to this research programme by providing an operational derivation of the quantum instrument formalism. Other justifications of quantum instruments have been given before \cite{flatt_gleason-busch_2017, masanes_measurement_2019}; the connection to our work is discussed in Sec.\ \ref{Sec: Discussion}.

This paper is organised as follows. In Sec.\ \ref{Sec: generalised update rules} we set the stage by describing the framework of theories with generalised state-update rules, and we review the assumptions that lead to viable state updates rules. Sec.\ \ref{Sec: Preparation indistinguishability} characterises quantum instruments operationally within the broader class of update rules via the condition of \textit{preparation indistinguishability}. Next, in Sec.\ \ref{Sec: Local consistency} we define local consistency and describe the connection to local tomography. Our main result is presented in Sec.\ \ref{Sec: Main result}: quantum instruments---or, equivalently,  update rules that do not allow one to identify the way in which mixed states were prepared---correspond precisely to locally consistent update rules. We conclude with a discussion in Sec.\ \ref{Sec: Discussion}.

\section{Theories with generalised state-update rules} \label{Sec: generalised update rules}

\textit{Generalised state-update theories} (GUTs),  introduced in \cite{fiorentino_beyond_2026}, differ from quantum theory only in their update rule assigning post-measurement states. They share four postulates with non-relativistic, finite-dimensional quantum theory:  ($\mathsf{S}$) the \textit{states} of a system correspond to density operators $\rho \in \mathcal{S}(\Hs)$, i.e. non-negative operators with unit trace acting on the finite-dimensional, separable and complex Hilbert space $\Hs$ associated with a system; ($\mathsf{T}$) the \textit{time evolution} of states is described by a unitary operator $U \in \mathcal{U}(\Hs)$, as is any other reversible transformation; ($\mathsf{C}$) the state space of a \emph{composite} system is obtained by tensoring the state spaces associated with its constituents, i.e. by $\mathcal{S}_{AB}=\mathcal{S}(\Hs_A \otimes \Hs_B)$, so that, given the state $\rho_{AB}$ of a composite system, the state of subsystem $A$ is obtained by tracing out the other one, $\rho_A = \text{Tr}_B \left[ \rho_{AB} \right]$, etc.; ($\mathsf{O}$) \textit{observable} quantities $M= \{P_x\}_{x=1}^n$ are represented by projective-valued measures (PVMs) that consist of  collections of mutually orthogonal projectors $P_x\in \mathcal{P}(\Hs)$, $P_xP_y=P_x \delta_{xy}$, that sum to the identity operator on $\Hs$, i.e.\ $\sum_x P_x=\id$, with each projector $P_x$ representing a possible outcome of a measurement of the observable $M$; ($\mathsf{B}$) the \emph{probability} that measuring the observable $M$ on a system in the state $\rho$ yields the outcome represented by $P_x$ is given by the \emph{Born rule}: $\text{prob}(x)=\text{Tr} \left[ \textcolor{modification}{P_x} \, \rho \right]$.

In quantum theory, the \textit{projection postulate} fixes post-measurements states: ($\mathsf{L}$)  if measuring $M$ on a system $A$ yields an outcome represented by the projection $P_x$, then the initial state $\rho \in \mathcal{S}(\Hs_A)$ will update according to \Luders rule,
\begin{equation} \label{Lueders}
     \rho \; \stackrel{x}{\longmapsto}  P_x \rho P_x \equiv \uruleL_A (P_x, \rho) \,,
\end{equation}
 with the subscript $A$ identifying the relevant subsystem. The post-measurement state  $\uruleL_A (P_x, \rho)$  is sub-normalised,\footnote{A \emph{sub-normalised} state is a non-negative operator on a Hilbert space with trace less than or equal to $1$, i.e.\ $\sigma \in \bar{\mathcal{S}}(\Hs) = \{ \lambda \rho : \lambda \in [0,1], \rho \in \mathcal{S}(\Hs) \}$.} and its trace equals the probability of the observed outcome, $\text{Tr} (\uruleL (P_x, \rho))=\text{Tr}(P_x \rho)$.  The \Luders rule must also specify how the joint state of a composite system $AB$ updates following a measurement on one of its constituents. For example, if the outcome $P_x^A \in \mathcal{P}(\Hs_A)$ is obtained in a \textit{local} measurement on subsystem $A$ of a composite system with Hilbert space $\Hs_A \otimes \Hs_B$, the \Luders rule maps the pre-measurement state $\rho_{AB} \in \mathcal{S}(\Hs_A \otimes \Hs_B)$ to a post-measurement state according to
\begin{equation} \label{eq: normalised collapsed bipartite state 2}
       \rho_{AB} \; \stackrel{x}{\longmapsto} \; P_x^A \otimes \id_B \, \rho_{AB} \, P_x^A\otimes \id_B \equiv \uruleL_{AB}(P_x^A,\rho_{AB}) \in \bar{\mathcal{S}}(\Hs_A \otimes \Hs_B)\, .
    \end{equation}

An update rule $\urule$ is a generalisation of the \Luders rule $\uruleL$ that consistently assigns post-measure\-ment states to both composite and non-composite systems while respecting six fundamental constraints A1-6 (cf.\ below). Given a joint state $\rho_{AB}$ and a local measurement outcome $P_x^A \in \mathcal{P}(\Hs_A)$, say, the sub-normalised joint state after the measurement will be given by $\urule_{AB}(P_x^A,\rho_{AB})$. Setting $\rho_A = \text{Tr}_B (\rho_{AB})$, the single-system update rule $\urule_A$ can be recovered from the update rule $\urule_{AB}$ for the composite system, 
\begin{equation} \label{eq: single rule from composite rule}
    \uruleA_A \left( P_x^A, \rho_A \right) = \text{Tr}_B \left( \uruleA_{AB} \left( P_x^A , \rho_{AB} \right) \right) \, .
\end{equation}
Next, we outline the physical requirements A1-6 that a state-update rule must satisfy. Their detailed mathematical formulation, taken from Ref.~\cite{fiorentino_beyond_2026}, is given in Eqs.~\eqref{eq: completeness & context-independence}-\eqref{eq: local commutativity} of Appendix \ref{Appendix: formal definition update rule}.

\begin{itemize}
    \item[(A1)] \textit{Completeness}: every measurement outcome specifies a unique post-measurement state.
    \item[(A2)] \textit{Context-independence}: the post-measurement state is determined entirely by the pre-measurement state and the observed outcome.
    \item[(A3)] \textit{Local covariance}: different observers provide consistent descriptions of the same experiment.
    \item[(A4)] \textit{Self-consistency}: the assigned post-measurement states must not depend on whether the probed system is regarded as part of a larger composite system or not.
    \item[(A5)] \textit{No-signalling}: measurements on separated subsystems must not enable communication.
    \item[(A6)] \textit{Local commutativity}: the order in which measurements on different subsystems are performed does not matter.
\end{itemize}

Violating any of these constraints would lead to inconsistencies or physically undesirable properties of measurements. Violating self-consistency, for example, would imply that an observer's choice of whether to regard a system as a \textit{sub}system (and how to partition its environment) would have measurable effects. Similarly, violating local commutativity would mean that the ordering of possibly space-like separated measurement-events does matter.

For convenience, \ignore{in addition to the six operational requirements listed above,} we impose two further requirements satisfied by \Luders rule: ($i$) the trace of the sub-normalised post-measurement states always yields the outcome probability as per Born's rule,
\begin{equation} \label{eq: consistency with Born rule}
    \text{Tr} \left[ \uruleA_{AB} \left( P_x^A , \rho_{AB} \right) \right] = \text{Tr}\left[ P_x^A   \, \text{Tr}_B \left( \rho_{AB} \right) \right] ,
\end{equation}
and ($ii$) the update rule is \textit{1-homogeneous} over states,\footnote{As shown in Appendix \ref{Appendix: formal definition update rule}, any update rule of interest is equivalent to a \textit{1-homogeneous} rule.} namely
\begin{equation} \label{eq: 1-homogeneity}
    \uruleA_{AB}  \left( P_x^A, \lambda \, \rho_{AB} \right) = \lambda \, \uruleA_{AB} \left( P_x^A, \rho_{AB} \right), \quad \lambda \in \left[0,1 \right] ,
\end{equation}
for all initial states $\rho_{AB} \in \bar{\mathcal{S}}(\Hs_A \otimes \Hs_B)$  and measurement outcomes $P_x^A\in\mathcal{P}(\Hs_A)$.

A GUT is then defined by equipping the standard postulates ($\mathsf{S}$)-($\mathsf{B}$) with an update rule $\urule$ that satisfies all the conditions outlined above (see Def.~\ref{def: AMT}, Appendix \ref{Appendix: formal definition update rule}). When performing a measurement of $(P_x^A+P_y^B)$ on $\Hs_A$, the effect on $\Hs_B$ is, in all GUTs,  the same as the one obtained by coarse-graining the outcomes $P_x^A$ and $P_y^A$. 
This property is a direct consequence of the no-signalling requirement A5, and it will be used when proving the main result in Sec.~\ref{Sec: Main result}. 
\begin{lem} \label{lem: NS implies linear wrt projectors when trace out}
    Let $\uruleA$ be an update rule. Then for all orthogonal $P_x^A,P_y^A \in \mathcal{P}(\Hs_A)$, $P_x^AP_y^A=O$, we have 
    \begin{equation} \label{eq: MM-NS implication}
        \text{Tr}_A \left( \uruleA_{AB} \left( P_x^A, \rho_{AB} \right) \right) + \text{Tr}_A \left( \uruleA_{AB} \left( P_y^A, \rho_{AB} \right) \right) = \text{Tr}_A \left( \uruleA_{AB} \left( P_x^A + P_y^B, \rho_{AB} \right) \right) \, ,
    \end{equation}
    for all $\rho_{AB} \in \bar{\mathcal{S}}(\Hs_A \otimes \Hs_B)$.
\end{lem}

\begin{proof}
    Let $P_z^A$ be the complement of $P_x^A+P_y^A$, i.e.\ $P_x^A+P_y^A+P_z^A=\id_A$, so $\{P_x^A,P_y^A,P_z^A \}$ defines an observable of $\Hs_A$ (for qubits, one has $P_z^A=O$ and the proof still holds). Clearly, $\{P_x^A+P_y^A, P_z^A\}$ is another observable of $\Hs_A$. No-signalling imposes that
    \begin{equation} \label{eq: nosignalling proof 1}
        \sum_j \text{Tr}_A \uruleA_{AB} \left( P_j^A, \rho_{AB} \right)   = \text{Tr}_A \left( \rho_{AB} \right) 
    \end{equation}
    for all states $\rho_{AB}$ and observables $\{ P_j^A \}_j$ on $\Hs_A$. Applying Eq.\ \eqref{eq: nosignalling proof 1} to the observables $\{P_x^A+P_y^A, P_z^A\}$ and $\{P_x^A,P_y^A,P_z^A \}$ leads to Eq.\ \eqref{eq: MM-NS implication}.
\end{proof}

Given a projection-valued measure $M=\{P_x\}_x$ defined on a Hilbert space $\Hs$, a \textit{quantum instrument} compatible with $M$ is a collection $\{ \mathcal{I}_x \}_x$ of quantum operations\footnote{Given a Hilbert space $\Hs$ representing a quantum system, and letting $\mathcal{L}(\Hs): \{ L : \Hs \to \Hs : L ( c \, \psi + \phi ) = c \, L ( \psi ) + L ( \phi ) \,\, \forall \, \psi,\phi \in \Hs, \, c \in \mathbb{C};\, \, \exists \, t \geq 0 : \norm{L\psi} \leq t \, \norm{\psi} \, \, \forall \, \psi \in \Hs  \}$ denote the space of linear bounded operators on $\Hs$, a quantum operation is a mapping $\mathcal{N}$ on $\mathcal{L}(\Hs)$ that is (i) linear: $\mathcal{N}(c_1 L_1+ c_2 L_2)=c_1 \, \mathcal{N}(L_1)+ c_2 \,  \mathcal{N}(L_2)$, for all $c_1, c_2 \in \mathbb{C}$, $L_1,L_2\in\mathcal{L}(\Hs)$; (ii) completely positive: the map $\mathcal{N} \otimes \mathcal{I}$ on $\mathcal{L}(\Hs \otimes \Hs^{\prime})$, where $\mathcal{I}$ is the identity on $\Hs^{\prime}$ and $\otimes$ denotes the tensor product, is positive for all finite dimensional extensions $\Hs^{\prime}$; (iii) trace non-increasing: $\tr{\left[\mathcal{N}(L) \right]}\leq \tr{\left(L\right)}$ for all $L \in\mathcal{L}(\Hs)$.} on $\mathcal{L}(\Hs)$ such that the relation
\begin{equation}
    \text{Tr} \left[  \mathcal{I}_x \left( \rho \right) \right] = \text{Tr} \left[  P_x \rho \right]
\end{equation}
holds  for each outcome label $x$ and for all states $\rho \in \mathcal{S}(\Hs)$.\footnote{Quantum instruments are usually defined as mappings from an outcome space $\left( X, \Sigma \right)$ to the set of quantum operations \cite{heinosaari_mathematical_2011}. However, since we will only deal with discrete observables, an instrument is completely determined by the finite set of operations $\{\mathcal{I}_x\}_x$.} In particular, the collection of quantum operations $\{\uruleL_{A,x}\}_x$, where $\uruleL_{A,x} (\rho)=\uruleL_A (P_x, \rho) =P_x \rho P_x$, each mapping $\bar{\mathcal{S}}(\Hs_A)$ to itself, defines the \textit{\Luders instrument} of $\{P_x\}_x$. Quantum instruments satisfy conditions A1-6, therefore they define valid update rules. However, generalised state-update rules are not required to be \textit{a priori} linear or completely positive. Indeed, explicit examples of non-quantum measurement behaviors giving rise to operationally meaningful GUTs exist (see \cite{fiorentino_beyond_2026}), some of which will appear in Sec.\ \ref{Sec: Preparation indistinguishability}. It follows that the set of update rules is strictly larger than the set of quantum instruments, indicating that the GUT framework is general enough to accommodate measurement behaviours beyond quantum theory; deriving the quantum instrument formalism within this framework is therefore non-trivial.

\section{Preparation indistinguishability} \label{Sec: Preparation indistinguishability}

A system exhibits \textit{preparation indistinguishability} if one cannot use  measurements (or sequences of measurements) to distinguish between operationally different preparations of the same mixed state. Conceptually, it is important to distinguish two types of mixtures. \textit{Proper} mixtures result from classical uncertainty about the ``true'' preparation of a system. It might only be known, for example, that a system resides in one of the states $\{\rho_i\}_{i=1}^N$ with some probability distribution $\{p_i \}_{i=1}^N$. An observer with this incomplete information would assign the mixed state $\rho = \sum_{i=1}^N p_i \rho_i$ to the system. Different proper mixtures---or \textit{Gemenge}, using terminology from \cite{busch_quantum_1996}---may correspond to the same mixed state $\rho$. \textit{Improper} mixtures, on the other hand, arise as reduced density operators of an entangled state. For example, an observer having access to only half of a qubit pair prepared in a maximally entangled state, say $\ket{\Psi^+}$, would use the maximally mixed state $\rho_A=\text{Tr}_B \left( \kb{\Psi^+}{\Psi^+} \right) = I_2/2$ to describe it.

The \Luders rule, then, is an example of an update rule satisfying preparation indistinguishability: sequential measurements on a composite system or any of its subsystems neither provide information nor modify the original state $\rho$ in such a way that the preparation of $\rho$ would be revealed. The GUT framework includes foil theories in which sequential measurements \emph{can} distinguish between proper and improper mixtures (see \cite{fiorentino_beyond_2026} for details), in stark contrast to standard quantum mechanics.

The form of the Born rule ensures that different preparations of same density matrix assign the same probability to each outcome of a \textit{single} measurement performed on a system. Preparation indistinguishability guarantees that this property also applies to any post-measurement state. Mathematically, preparation indistinguishability follows for a general update rule $\urule_{AB}$ if it is \textit{convex-linear} over the set of joint states $\bar{\mathcal{S}}(\Hs_A \otimes \Hs_B)$ for any local outcome $P_x \in \mathcal{P}(\Hs_A)$.

\begin{defn} [Preparation indistinguishability] \label{def: preparation indistinguishability}
    An update rule $\urule$ on a bi-partite system satisfies \emph{preparation indistinguishability} if the relation 
    \begin{equation} \label{eq: linear update rule defr}
        \uruleA_{AB} \left( P_x^A, \sum_{i=1}^N p_i \rho_i \right) =  \sum_{i=1}^N p_i \uruleA_{AB} \left( P_x^A, \rho_i \right) 
    \end{equation}
holds for all sets $\{ \rho_i\}_{i=1}^N \subset \mathcal{S}(\Hs_A \otimes \Hs_B) $ with finitely many elements $N\in \mathbb{N}$, for all probability distributions $\{p_i\}_{i=1}^N$, and for all local measurement outcomes $P_x^A \in \mathcal{P} (\Hs_A)$; an analogous condition must hold for local measurements carried out on the  subsystem $\Hs_B$.
\end{defn} 

If the update rule is convex-linear,  then the conceptual distinction between proper and improper mixtures has no operational equivalent. Nonlinear update rules, however, may allow observers to distinguish between proper and improper mixtures, and even between different Gemenge corresponding to the same proper mixture. Non-collapsing (or \emph{passive}) measurements, defined by the update rule 
\begin{equation} \label{eq: passive rule composite systems}
        \uruleP_{AB} \left( P_x^A, \rho_{AB} \right) = \frac{\text{Tr} \left( P_x^A \otimes \id_B \rho_{AB} \right) \rho_{AB}}{\text{Tr} \left( \rho_{AB}\right) }  \, ,
\end{equation}
represent a simple example of a nonlinear update rule. Its properties, including the consequences for the distinguishability of mixtures, have been studied thoroughly in Refs.~\cite{fiorentino_quantum_2023, fiorentino_beyond_2026}. Thus, nonlinear update rules may give rise to theories in which a density matrix does \textit{not} provide a complete description of the state of an individual system.

Importantly, an update rule $\urule_{AB}$ that is manifestly nonlinear for measurements performed on a system as a whole, may reduce to a convex-linear single-system rule $\urule_A$. For example, the update rule 
\begin{equation} \label{eq: correlation-free rule}
    \urule_{AB}^{\mathsf{locL}}\left(P_x^A,\rho_{AB}\right)=\frac{\uruleL_{A}\left(P_x^A, \text{Tr}_{B} \left(\rho_{AB}\right)\right) \otimes \text{Tr}_{A}\left(\rho_{AB}\right)}{\text{Tr}\left(\rho_{AB}\right)} \, ,
\end{equation}
turns out to be \textit{locally-L{\"u}ders}: letting $\rho_A = \text{Tr}_B (\rho_{AB})$, we obtain
\begin{equation}
    \urule_{A}^{\mathsf{locL}}\left(P_x^A,\rho_{A}\right) = \text{Tr}_B \left( \urule_{AB}^{\mathsf{locL}} \left( P_x^A , \rho_{AB} \right) \right) = \urule_{A}^{\mathsf{L}}\left(P_x^A,\rho_{A}\right) \, .
\end{equation}
The rule $\urule_{AB}^{\mathsf{locL}}\left(P_x^A,\rho_{AB}\right)$ describes measurements that locally behave as in standard quantum theory, but without affecting the state of the ``unmeasured" subsystems (as discussed in more detail in  \cite{fiorentino_beyond_2026}). In other words, distant parties might not observe any correlations between their respective outcomes, even if the system originally resides in an entangled state.

The example of the \textit{locally-L{\"u}ders} rule given in Eq.\ \eqref{eq: correlation-free rule} demonstrates that imposing convex-linearity at the single-system level is \textit{not} sufficient to ensure preparation indistinguishability. What is more, two distinct update rules exhibiting the same single-system behaviour (such as $ \urule^{\mathsf{locL}}$ and $\urule^{\mathsf{L}}$) may lead to different predictions.

The \emph{depolarising} update rule $\urule^{\mathsf{dep}}_{AB}$  \cite{fiorentino_beyond_2026} is another example of a convex-linear update rule that differs from the \Luders projection. Is defined as   
\begin{equation} \label{eq: depolarising rule composite systems}
 \urule^{\mathsf{dep}}_{AB} \left( P_x^A, \rho_{AB} \right) = \left( \urule^{\mathsf{dep}}_{A,x} \otimes \mathcal{I}_B \right) \left( \rho_{AB} \right) \, ,
\end{equation}
where 
\begin{equation}\urule^{\mathsf{dep}}_{A,x}(\cdot) \equiv \urule^{\mathsf{dep}}_{A}(P^A_x,\cdot) \equiv  \text{Tr} \left( P_x^A \cdot \right) \id_{A}/d_A\,,
\end{equation}
and $d_A= \text{dim} (\Hs_A)$. This rule gives rise to a theory that is manifestly  different from quantum theory: all measurements leave the system in a post-measurement state that contain no information whatsoever about the original state.

Given a convex-linear single-system rule $\urule_A(P_x)$ mapping $\bar{\mathcal{S}}(\Hs_A)$ to itself (where $P_x$ is an arbitrary outcome on $\Hs_A$), it can be extended uniquely to a linear map  $\urule_A(P_x) \otimes \mathcal{I}_B$ acting on the states $\bar{\mathcal{S}}(\Hs_A \otimes \Hs_B)$ of a larger system containing the original one. The extension is a valid update rule for the composite system if and only if $\urule_A(P_x)$ is completely positive. Therefore, an update rule $\urule_{AB}$ satisfying preparation indistinguishability must necessarily take the form $\urule_A(P_x) \otimes \mathcal{I}_B$ for some linear and completely positive map $\urule_A$. This brief argument shows that rules satisfying preparation indistinguishability correspond exactly to quantum instruments.

\section{Locally consistent measurements} \label{Sec: Local consistency}

We introduce \emph{local consistency of measurements}---or just \emph{local consistency}, for short---as a central notion that will allow us to characterise preparation indistinguishability in an alternative way, shown in Thm.~\ref{thm: SI and MM are equivalent} of Sec.~\ref{Sec: Main result}.   

\begin{defn} [Local consistency] \label{def: local consistency}
    An update rule $\uruleA$ is said to be locally consistent if, for all $\rho_{AB} \in \bar{\mathcal{S}}(\Hs_A \otimes \Hs_B)$, $P_x^A\in \mathcal{P}(\Hs_A)$ and $P_y^B\in \mathcal{P}(\Hs_B)$, we have
\begin{equation} \label{eq: MM full}
    \text{Tr} \left( P_x^A \otimes P_y^B \rho_{AB} \right) = \text{Tr} \left( \id_A \otimes P_y^B \uruleA_{AB} \left( P_x^A, \rho_{AB} \right) \right) = \text{Tr} \left( P_x^A \otimes \id_B \uruleA_{AB} \left( P_y^B, \rho_{AB} \right) \right) \, .
\end{equation}
\end{defn}

Eq.\ \eqref{eq: MM full} means that the same outcome probabilities are obtained if we measure $P_x^A$ and $P_y^B$ individually on their respective subsystems (in any order) or if we measure the outcome $ P_x^A \otimes P_y^B$ on the composite system. The second equality in \eqref{eq: MM full} is an immediate consequence of local commutativity (A6).%

The set of \textit{locally consistent} update rules is given by those for which $p(x,y)= \text{Tr}(P_x \otimes P_y \rho_{AB} )$ can be treated as describing a joint probability arising from two local measurements. It is strictly smaller than the full set of update rules.   

Theories with generalised update rules do contain examples in which measurements are \emph{not} locally consistent. To see this, take any GUT scenario involving two sequential measurements with distinct outcomes, hence involving the update rule twice. Suppose the measurement on $A$ with outcome $P_x^A$ is performed before that on $B$ with outcome $P_y^B$---note that, due to local commutativity, the specific choice of ordering does not matter. After the first measurement, the initial state $\rho_{AB}$ becomes $\uruleA_{AB} \left( P_x^A , \rho_{AB} \right)$ and after the second measurement, it becomes $\uruleA_{AB} \left(   P_y^B, \uruleA_{AB} \left( P_x^A , \rho_{AB} \right) \right)$. The joint probability that the two measurements performed on different subsystems yield $P_x^A$ and $P_y^B$, respectively, is given by 
\begin{equation}
   p(x,y)=\text{Tr}\left[ \uruleA_{AB} \left(   P_y^B, \uruleA_{AB} \left( P_x^A , \rho_{AB} \right) \right) \right] = \text{Tr} \left[  \left(  I^A \otimes  P_y^B \right) \uruleA_{AB} \left( P_x^A , \rho_{AB}  \right)  \right] \, .
\end{equation}

For instance, for the non-collapsing update rule $\uruleP$ introduced in Eq.\ \eqref{eq: passive rule composite systems}, this expression reduces to 
\begin{equation} \label{passivemmts}
    p(x,y) = \text{Tr}(P_x^A \otimes I^B \rho_{AB}) \text{Tr}(I^A \otimes P_y^B \rho_{AB}) \neq \text{Tr}(P_x^A \otimes P_y^B \rho_{AB}) \, ,
\end{equation}
where for simplicity we assumed that $\rho_{AB}$ is normalised. Hence, in the GUT characterised by $\uruleP$, performing a \textit{single} measurement on the composite system yielding the outcome $P_x^A \otimes P_y^B$ is operationally different from performing \textit{two} local measurements yielding $P_x^A$ and $P_y^B$ (and sharing notes). This is, in a sense, akin to what happens in \textit{real quantum theory}, where $\sigma_y \otimes \sigma_y $ is a valid observable for a two-\textit{rebit} composite system, but it cannot be measured by two mono-partite devices, each measuring $\sigma_y$ on one rebit \cite{wootters1990local}.

We will now discuss the subtle relation of local consistency  to local tomography and to local distiguishability, including their formalisation in the context of operational theories.

\textit{Local tomography} refers to the property according to which local measurements on individual subsystems followed by classical communication (known as LOCC) \textit{are sufficient} to tomographically reconstruct arbitrary joint states. To obtain measurement statistics or expectation values for these measurements, an infinite ensemble of identically prepared system may be required. This is especially true for GUTs characterised by convex-linear update rules, where post-measurement states are assigned by quantum instruments and the principle of ``no information without disturbance'' applies \cite{busch_no_2009}.

Local tomography is a common feature in several approaches that derive quantum theory---or specific aspects of it---from a small set of assumptions \cite{masanes_derivation_2011, galley_any_2018, chiribella_informational_2011, chiribella_probabilistic_2010, barnum_local_2014, niestegge_local_2020, dakic_quantum_2009, hardy_quantum_2001, hardy_reconstructing_2015, hardy_reformulating_2011}. This assumption is often expressed within frameworks such as generalised probabilistic theories (GPTs), operational probabilistic theories (OPTs), or quantum logic.

Clearly, locally consistent update rules make for locally tomographic theories. However, \textit{passive quantum theory} \cite{fiorentino_quantum_2023}, characterised by the non-collapsing rule $\uruleP$ that does not create correlations between local measurements, violates local tomography, as discussed after Eq.~\eqref{passivemmts}. We are not aware of a straightforward argument for the equivalence of the two properties; in fact, it may be possible that, while different from that of quantum theory, the joint probability formula holding in a non-locally consistent GUT is such that any joint state can be reconstructed via local measurements alone.

The concept of \textit{local distinguishability} refers to the property that any pair of unknown joint states can be distinguished by the statistics of local measurements only. For all practical purposes, local tomography and local distinguishability are equivalent. If any joint state can be reconstructed via local measurements alone, then any two different states will differ in the expectation value of at least one local measurement. Conversely, if one can distinguish an unknown state $\rho$ from any other state $\sigma \neq \rho$ via local measurements, then one can effectively set up a tomographic procedure where local measurements are used to rule out all states but the given one, i.e. $\sigma$.

In \cite{masanes_derivation_2011}, Masanes and M\"{u}ller consider generalised probabilistic theories (GPTs) and assume, among other properties, that ``the state of a composite system is characterized by the statistics of measurements on the individual components''. However, within the GPT framework, ``the joint probability of two arbitrary local measurement outcomes $x, y$ is given by $p(x,y)= (P_x \otimes P_y)(\psi_{AB})$'' which, in the special case of quantum theory, reduces to $p(x,y)= \text{Tr}(P_x \otimes P_y \psi_{AB} )$. In fact, we are only aware of quantum foil theories in which, by construction, products of operators (or products of ``effects'') always represent joint outcomes of local measurements. In the GUT framework, it is true that real numbers of the form $\text{Tr}(P_x \otimes P_y \rho_{AB} )$ are sufficient to reconstruct an arbitrary state $\rho_{AB}$ (as the set of product projectors is informationally complete for states in the set $\bar{\mathcal{S}}(\Hs_A \otimes \Hs_B)$); however, it is not straightforward that $p(x,y)= \text{Tr}(P_x \otimes P_y \psi_{AB} )$ can always be \textit{interpreted} as a joint probability arising from \textit{two} local measurements performed on separate subsystems, as already discussed.

To conclude this section, we point out that the local consistency of measurements is a rather straightforward consequence of indistinguishability.

\begin{lem} \label{lem: SI implies LC}
    If the update rule $\urule$ satisfies preparation indistinguishability, then it satisfies local consistency.
\end{lem}
\begin{proof}
   If the update rule is preparation indistinguishable, then the single-systems map $\uruleA_A$ is linear and completely positive. Therefore, it has an operator-sum Kraus representation $\uruleA_A \left( P_x^A, L \right) = \sum_r K_r \, L \, K_r^{\dagger}$, where $L \in \mathcal{L}(\Hs_A)$ ($\mathcal{L}(\Hs_A)$ is the space of linear and bounded operators on $\Hs_A$) and $\sum_r K_r^{\dagger}\, K_r = P_x^A$ \cite{heinosaari_mathematical_2011}. Then we can write
   \begin{align}
      \mbox{}& \tr{\left[ \left( \id \otimes P_y^B \right)  \left(  \uruleA_A \left( P_x^A \right) \otimes \mathcal{I}^B \right) \left( \rho_{AB}  \right) \right]} = \tr{ \left[ \sum_r \left( \id \otimes P_y^B \right) \left( K_r \otimes \id \right) \, \rho_{AB} \, \left( K_r^{\dagger} \otimes \id \right) \right]}\\
       &= \tr{ \left[ \sum_r \left( K_r^{\dagger}K_r  \otimes \id \right) \left( \id \otimes P_y^B \right) \, \rho_{AB}  \right]}
       = \tr{\left( P_x^A \otimes P_y^B \, \rho_{AB} \right)},
   \end{align}
   since the operators $K_r \otimes \id$ and $\id \otimes P_y^B$ commute for all values of $r$ and $y$.
\end{proof}
A proof of the converse of this statement will be the focus of Sec.~\ref{Sec: Main result} leading to our main result.

\section{Deriving the linearity of quantum instruments} \label{Sec: Main result}

In this section, we will prove the converse of Lemma~\ref{lem: SI implies LC}: it is impossible to determine how a mixed state has been prepared if the measurements in a theory are locally consistent. The resulting equivalence of the two concepts essential for the proof of Theorem \ref{thm: SI and MM are equivalent}. 

To begin, we present an alternative way to describe the property of local consistency.

\begin{lem} \label{lem: MM same Luders behaviour on unmeasured}
    An update rule $\uruleA$ is locally consistent if and only if 
    \begin{equation}
    \mathrm{Tr}_A ( \uruleA_{AB}(P_x^A, \rho_{AB})) = \mathrm{Tr}_A ( \uruleL_{AB}(P_x^A, \rho_{AB}))
    \end{equation}
    for all $P_x^A \in \mathcal{P}(\Hs_A)$ and $\rho_{AB} \in \bar{\mathcal{S}}(\Hs_A \otimes \Hs_B)$.
\end{lem}
Thus, locally consistent update rules are exactly those that have the same effect on the unmeasured subsystem(s) $\Hs_B$ as does the \Luders rule. This result is equivalent to a statement made by Ozawa~\cite{ozawa_quantum_1984, ozawa_quantum_1998}.
\begin{proof}
    By using properties of the trace, we have
    \begin{equation} \label{eq: Luders on unmeasured 1}
        \text{Tr} \left( P_x^A \otimes P_y^B \rho_{AB} \right) = \text{Tr} \left( \id_A \otimes P_y^B \left( P_x^A \otimes \id_B \rho_{AB} P_x^A \otimes \id_B \right) \right) = \text{Tr} \left( \id_A \otimes P_y^B \uruleL_{AB}(P_x^A, \rho_{AB}) \right) \, .
    \end{equation}
    If $\uruleA$ is locally consistent, one must have
    \begin{equation} \label{eq: Luders on unmeasured 2}
        \text{Tr} \left( P_x^A \otimes P_y^B \rho_{AB} \right) = \text{Tr} \left( \id_A \otimes P_y^B \uruleA_{AB} \left( P_x^A, \rho_{AB} \right) \right) \, .
    \end{equation}
    Comparing Eqs.\ \eqref{eq: Luders on unmeasured 1} and \eqref{eq: Luders on unmeasured 2} we obtain that
    \begin{equation}
        \text{Tr}_A \left( \uruleA_{AB} \left( P_x^A, \rho_{AB} \right) \right) = \text{Tr}_A \left( \uruleL_{AB} \left( P_x^A, \rho_{AB} \right) \right)
    \end{equation}
    for all $P_x^A \in \mathcal{P}(\Hs_A)$ and $\rho_{AB} \in \bar{\mathcal{S}}(\Hs_A \otimes \Hs_B)$ since a (subnornmalized) density matrix is determined uniquely by its expectations with respect to all projections.   

    For the converse, suppose $\text{Tr}_A ( \uruleA_{AB}(P_x^A, \rho_{AB})) = \text{Tr}_A ( \uruleL_{AB}(P_x^A, \rho_{AB}))$, then we have that 
    \begin{align}
        \text{Tr} \left( \id_A \otimes P_y^B \uruleA_{AB} \left( P_x^A, \rho_{AB} \right) \right) &= \text{Tr} \left(  P_y^B \text{Tr}_A \uruleA_{AB}(P_x^A, \rho_{AB}) \right) \nonumber = \text{Tr} \left(  P_y^B \text{Tr}_A \uruleL_{AB}(P_x^A, \rho_{AB}) \right) \nonumber \\
        &= \text{Tr} \left( \id_A \otimes P_y^B \uruleL_{AB}(P_x^A, \rho_{AB}) \right) = \text{Tr} \left( P_x^A \otimes P_y^B \rho_{AB} \right) \, ,
    \end{align}
    where we used Eq.\ \eqref{eq: Luders on unmeasured 1} in the last step. An analogous calculation holds for the reverse time-ordering for $P_x^A$ and $P_y^B$.
\end{proof}
Now recall von Neumann's measurement scheme, according to which a PVM is actually performed on an ancilla coupled to the main system. By assuming the quantum-mechanical joint probability formula (as a consequence of local consistency), it then follows that the main (unmeasured!) system undergoes a transformation that is described by a quantum instrument. In essence, this is the way in which Ozawa justifies quantum instruments \cite{ozawa_quantum_1984, ozawa_quantum_1998}. 

In the GUT framework, however, Lemma \ref{lem: MM same Luders behaviour on unmeasured} alone is insufficient. We are interested in the transformation of the \textit{joint} state of the composite system $AB$ following a local measurement. Therefore, a stronger result is needed: local consistency must not only imply linear transformations of subsystem states but also of the joint initial state of a composite system. Theorem \ref{thm: SI and MM are equivalent}---our main result---shows that this property indeed holds for locally consistent measurements, by demonstrating its equivalence with preparation indistinguishability.

\begin{thm} \label{thm: SI and MM are equivalent}
    An update rule $\uruleA$ satisfies preparation indistinguishability if and only if it is locally consistent.
\end{thm}
\begin{proof}
    Since Lemma \ref{lem: SI implies LC} states that preparation indistinguishability implies local consistency, we only need to consider the converse. An update rule $\urule$ satisfies preparation indistinguishability if
    \begin{equation} \label{eq: linear urule}
        \uruleA_{AB} \left( P_x^A, \sum_{i=1}^N p_i \rho_i \right) =  \sum_{i=1}^N p_i \uruleA_{AB} \left( P_x^A, \rho_i \right) 
    \end{equation}
    holds for any finite set of normalised pure joint states $ \{ \rho_i\in \mathcal{S}(\Hs_A \otimes \Hs_B)\}_{i=1}^N $, any probability distribution $\{p_i\}_{i=1}^N$, and any local outcome $P_x^A \in \mathcal{P} (\Hs_A)$.\footnote{Technically, an analogous condition is required to hold for any local outcome of subsystem $B$, but we will not need it for the proof.} We assume without loss of generality that $N$ is finite, and that each state $\rho_i$ is pure: if $\uruleA_{AB} (P_x^A)$ is convex-linear with respect to pure joint states, it is also convex-linear with respect to mixed states.
        
    We will combine the defining properties of update rules with local consistency to show that Eq.\ \eqref{eq: linear urule} must hold. For simplicity, we will split the proof into three parts. In a first step, we show that the locally consistent map $\urule_{AB}$ acts linearly when occurring inside an ``outer'' update rule resulting from a subsequent measurement. In Part II, we introduce a ``virtual'' ancillary system to essentially pull a summation outside of the ``outer'' update rule. Finally, given this particular form of the update rule, we are able to establish the convex-linear structure implying preparation indistinguishability (Part III).

    \paragraph{Part I.} Let $\rho = \sum_{i=1}^N p_i \rho_i$, with pure states $\rho_i$ of the composite system. Given the joint post-measure\-ment state $\uruleA_{AB} \left( P_x^A, \rho \right) $ for some $P_x^A \in \mathcal{P}(\Hs_A) $, the expression $ \text{Tr} \left( P_z^A \otimes P_y^B  \uruleA_{AB} \left( P_x^A, \rho \right)  \right)$ equals the probability that a subsequent (global) measurement on the composite system yields the outcome represented by $P_z^A \otimes P_y^B$; the projectors $P_z^A \in \mathcal{P}(\Hs_A)$ and $P_y^B \in \mathcal{P}(\Hs_B)$ are arbitrary and, without loss of generality, we assume them to have rank $1$. Since the update rule $ \uruleA_{AB}$ is locally consistent, we can write
\begin{equation} \label{eq: LC on lhs}
        \text{Tr} \left( P_z^A \otimes P_y^B  \uruleA_{AB} \left( P_x^A, \rho \right)  \right) = \text{Tr} \left( P_z^A \otimes \id_B  \uruleA_{AB} \left( P_y^B , \uruleA_{AB} \left( P_x^A, \rho \right) \right) \right) \, .
    \end{equation}
     Recalling that  the update rule $ \uruleA_{AB}$  is also locally commutative (see Eq.\ \eqref{eq: local commutativity} in Appendix \ref{Appendix: formal definition update rule})---that is,
\begin{equation}
         \uruleA_{AB}(P_x^A, \uruleA_{AB}(P_y^B, \rho)) = \uruleA_{AB}(P_y^B, \uruleA_{AB}(P_x^A, \rho))
     \end{equation}
     holds for all $P_x^A \in \mathcal{P}(\Hs_A)$, $P_y^B \in \mathcal{P}(\Hs_B)$ and joint states $\rho$---we  obtain
\begin{equation} \label{eq: local commutativity step}
        \text{Tr} \left( P_z^A \otimes \id_B  \uruleA_{AB} \left( P_y^B , \uruleA_{AB} \left( P_x^A, \rho \right) \right) \right) = \text{Tr} \left( P_z^A \otimes \id_B  \uruleA_{AB} \left( P_x^A , \uruleA_{AB} \left( P_y^B, \rho \right) \right) \right)  \, .
    \end{equation}
    Using properties of the trace and Eq.~\eqref{eq: single rule from composite rule} which follows from self-consistency A4 of the $\uruleA_{AB}$ (cf. Eq.~\eqref{eq: self-consistency} in Appendix A), we rewrite the right-hand-side of this equation to find
    \begin{align} \label{eq: int step 1}
        \text{Tr} \left( P_z^A \otimes \id_B  \uruleA_{AB} \left( P_x^A , \uruleA_{AB} \left( P_y^B, \rho \right) \right) \right) &= \text{Tr} \left( P_z^A \text{Tr}_B \left( \uruleA_{AB} \left( P_x^A , \uruleA_{AB} \left( P_y^B, \rho \right) \right) \right) \right) \nonumber \\ &=\text{Tr} \left( P_z^A \uruleA_{A} \left( P_x^A , \text{Tr}_B \left( \uruleA_{AB} \left( P_y^B, \rho \right) \right)\right) \right)  \, .
    \end{align}
Next, we apply Lemma \ref{lem: MM same Luders behaviour on unmeasured} to express the reduced state $\text{Tr}_B \left( \uruleA_{AB} \left( P_y^B, \rho \right) \right)$ appearing in Eq.\ \eqref{eq: int step 1} as 
\begin{align} \label{eq: int step 2}
        \text{Tr}_B \left( \uruleA_{AB} \left( P_y^B, \rho \right) \right) &= \text{Tr}_B \left( \uruleL_{AB} \left( P_y^B, \sum_{i=1}^N p_i \rho_i \right) \right) \nonumber  = \text{Tr}_B \left( \sum_{i=1}^N p_i \uruleL_{AB} \left( P_y^B, \rho_i \right)  \right) \nonumber \\ &= \sum_{i=1}^N p_i \text{Tr}_B \left( \uruleL_{AB} \left( P_y^B, \rho_i \right) \right)   = \sum_{i=1}^N p_i \text{Tr}_B \left( \uruleA_{AB} \left( P_y^B, \rho_i \right) \right) \, ,
    \end{align}
    where we used linearity of the \Luders rule over joint states in the second step, linearity of the partial trace in the third step, and, finally, Lemma \ref{lem: MM same Luders behaviour on unmeasured} once again. Substituting this identity into Eq.\ \eqref{eq: int step 1} leads to the relation
    \begin{equation} \label{eq: int step 3}
        \text{Tr} \left( P_z^A \uruleA_{A} \left( P_x^A , \text{Tr}_B \left( \uruleA_{AB} \left( P_y^B, \rho \right) \right)\right) \right)  = \text{Tr} \left( P_z^A \uruleA_{A} \left( P_x^A , \sum_{i=1}^N p_i \text{Tr}_B \left( \uruleA_{AB} \left( P_y^B, \rho_i \right) \right) \right) \right) \, .
    \end{equation}
 Since Eq.\ \eqref{eq: int step 3} holds for any projector $P_z^A$,  we have established an identity of post-measurement states on subsystem $A$ corresponding to formally different pre-measurement states,
    \begin{equation} \label{eq: mid step}
        \uruleA_{A} \left( P_x^A , \text{Tr}_B \left( \uruleA_{AB} \left( P_y^B, \rho \right) \right)\right) = \uruleA_{A} \left( P_x^A , \sum_{i=1}^N p_i \text{Tr}_B \left( \uruleA_{AB} \left( P_y^B, \rho_i \right) \right) \right) \, .
    \end{equation}
\ignore{ \equiv \uruleA_{A} \left( P_x^A , \sum_{i=1}^N p_i \sigma_{A,i} \right)}
The terms of the convex combination on the right-hand-side are, in fact, sub-normalised projectors on $\mathcal{H}_A$, 
\begin{align} \label{eq: renaming states phi}
        \text{Tr}_B \left( \uruleA_{AB} \left( P_y^B, \rho_i \right) \right) \equiv \sigma_{A,i} = \lambda_i\kb{s_i}{s_i}\in \bar{\mathcal{S}}(\Hs_A) \,,\quad i=1\ldots N \, ,
    \end{align}
where 
\begin{equation} \label{deflambdai}
    \lambda_i = \text{Tr}(\id_A \otimes P_y^B \rho_i) \in [0,1]\,.
\end{equation}
\ignore{We justify this fact by showing that the operators $\sigma_{A,i}$ are multiples of projection operators,}

Eq.~\eqref{eq: renaming states phi} is a consequence of Lemma \ref{lem: MM same Luders behaviour on unmeasured}: any locally consistent update rule must leave the  \textit{unmeasured} subsystem in the same state as the \Luders rule. More specifically, consider a local \Luders measurement $P_y^B$ with \textit{non-degenerate} outcomes performed on the state $\rho_i$ which represents a pure normalised state of $\Hs_A \otimes \Hs_B$. It will result in the global sub-normalised pure product state $\lambda_i ( \kb{s_i}{s_i} \otimes \xi_i^L)$ of $\Hs_A \otimes \Hs_B$, where   $\xi_i^L$ projects to a normalised pure state of $\Hs_B$; this outcome occurs with probability $\lambda_i$, in line with Born's rule given in \eqref{deflambdai}.
Therefore, a locally consistent measurement of  $P_y^B$ involving the update rule $\urule_{AB}$ must send $\rho_i$ to a sub-normalised product state of the form $\sigma_{A,i} \otimes \xi_i$, where $\xi_i \in \mathcal{S}(\Hs_B)$ could be any state of subsystem $B$, not necessarily the density matrix of a pure state. 

In the next step, we will show that carrying out the summation on the right-hand side of Eq.~ \eqref{eq: mid step} commutes with applying the update rule $\urule_A$ to the sum, i.e. that 
    \begin{equation} \label{eq: mid step 2}
        \uruleA_{A} ( P_x^A , \sum_{i=1}^N p_i \, \sigma_{A,i} ) =
        \sum_{i=1}^N p_i \, \uruleA_{A} \left( P_x^A ,\sigma_{A,i}  \right) \, 
    \end{equation}
    holds.
    
\paragraph{Part II.}     
    Defining $\mu_i=p_i \lambda_i \in [0,1]$ and substituting $\sigma_{A,i} = \lambda_i \kb{s_i}{s_i}$ (cf. Eq.\ \eqref{eq: renaming states phi}) turns Eq.\ \eqref{eq: mid step} into the relation
    \begin{equation} \label{eq: uruleA with si factors}
        \uruleA_{A} \left( P_x^A , \sum_{i=1}^N p_i \sigma_{A,i} \right) = \uruleA_{A} \left( P_x^A , \sum_{i=1}^N s_i \kb{s_i}{s_i} \right)  \, .
    \end{equation}
    Introducing $\mu \equiv \sum_{i=1}^N \mu_i \in [0,1]$, we are led to treat two separate cases, either $\mu=0$ or $\mu\neq 0$. The case $\mu=0$ occurs if and only if $\lambda_i=0$ for all $i$ (with nonzero $p_i$) which implies that 
    \begin{equation} \label{case mu =0}
        \uruleA_{AB} ( P_y^B, \rho_i ) = O \quad \Rightarrow\quad  \uruleA_{AB} ( P_y^B, \rho ) = O\,,\quad i=1\ldots N\,, 
    \end{equation} since assigning probability zero to obtaining outcome $P_y^B$ in all states $\rho_i$ is only compatible with assigning vanishing probability to that outcome in the state $\rho$. Hence, Eq.\ \eqref{eq: linear urule}---more specifically, the analog of \eqref{eq: linear urule} for measurements on $\Hs_B$---is trivially satisfied.
    
    Next, we assume $\mu $ to be nonzero, $\mu \in (0,1]$. Consider a normalised state of $\Hs_A \otimes \Hs_C$ of the form
    \begin{equation} \label{eq: psi vectors def}
        \ket{\Psi} = \sum_{k=1}^N \sqrt{\frac{\mu_k}{\mu}} \ket{s_k} \otimes \ket{k} \, ,
    \end{equation}
    where $\Hs_C$ is a Hilbert space of dimension $N$, with orthonormal basis $\{ \ket{k} \}_{k=1}^N$ and associated rank-1 projectors $P_k^C=\kb{k}{k} \in \mathcal{P}(\Hs_C)$; recall that the states $\{\ket{s_k}\}$ introduced before do not have to be orthogonal. Then, tracing out system $C$ from the (possibly) sub-normalised pure state $\rho_\psi \equiv \rho_{AB,\Psi} = \mu \kb{\Psi}{\Psi}$ is given by    \begin{equation} \label{eq: reason for psi vectors}
        \text{Tr}_C \left( \uruleA_{AC} \left( P_k^C, \rho_{\Psi} \right)  \right) = \mu_k \kb{s_k}{s_k} \, ,
    \end{equation}
    as follows from Lemma \eqref{lem: MM same Luders behaviour on unmeasured}, i.e. the local consistency of measurements for the combined system $AC$. Substituting this identity into Eq.\ \eqref{eq: uruleA with si factors} leads to
    \begin{equation}
        \uruleA_{A} \left( P_x^A , \sum_{k=1}^N \mu_k \kb{s_k}{s_k} \right)   
        = \uruleA_{A} \left( P_x^A , \sum_{k=1}^N \text{Tr}_C \left(  \uruleA_{AC} \left( P_k^C, \rho_{\Psi} \right)  \right) \right) \, .
    \end{equation}
    We use Lemma \ref{lem: NS implies linear wrt projectors when trace out} repeatedly to express the state to which $\uruleA_{AC}$ is applied as
    \begin{equation}  \label{eq: return step 1}
        \sum_{i=1}^N \text{Tr}_C \left(  \uruleA_{AC} \left( P_i^C, \rho_{\psi} \right)  \right) =   \text{Tr}_C \left(  \uruleA_{AC} \left( \sum_{i=1}^N P_i^C, \rho_{\psi} \right)  \right)  = \text{Tr}_C \left(  \uruleA_{AC} \left( \id_C, \rho_{\Psi} \right)  \right) \, ,
    \end{equation}
    which then leads to
    \begin{equation} \label{eq: return step 2}
        \uruleA_{A} \left( P_x^A , \sum_{k=1}^N \mu_k \kb{s_k}{s_k} \right) = \uruleA_{A} \left( P_x^A , \text{Tr}_C \left(  \uruleA_{AC} \left( \id_C, \rho_{\Psi} \right)  \right) \right) \, .
    \end{equation}
    Using the self-consistency relation between the update rules for a composite system and a subsystem (see Eq.\ \eqref{eq: single rule from composite rule}) and, subsequently, local commutativity, we obtain
    \begin{equation} \label{eq: return step 3}
        \uruleA_{A} \left( P_x^A , \text{Tr}_C \left(  \uruleA_{AC} \left( \id_C, \rho_{\Psi} \right)  \right) \right) = \text{Tr}_C \left( \uruleA_{AC} \left( P_x^A ,   \uruleA_{AC} \left( \id_C, \rho_{\Psi} \right)  \right) \right)  =\text{Tr}_C \left( \uruleA_{AC} \left( \id_C ,   \uruleA_{AC} \left( P_x^A, \rho_{\Psi} \right)  \right) \right) \, .
    \end{equation}
    Applying Lemma \ref{lem: NS implies linear wrt projectors when trace out}---``backwards" compared to its use in Eq.\ \eqref{eq: return step 1})---followed by local commutativity and self-consistency (of an update rule according to Eq.\ \eqref{eq: single rule from composite rule})  yields
    \begin{align} 
        \text{Tr}_C \mbox{ } & \left( \uruleA_{AC} \left( \id_C ,   \uruleA_{AC} \left( P_x^A, \rho_{\Psi} \right)  \right) \right) 
        = \sum_{k=1}^N \text{Tr}_C \left( \uruleA_{AC} \left( P_k^C ,   \uruleA_{AC} \left( P_x^A, \rho_{\Psi} \right)  \right) \right) \nonumber \\  & 
        = \sum_{k=1}^N \text{Tr}_C \left( \uruleA_{AC} \left( P_x^A ,   \uruleA_{AC} \left( P_k^C, \rho_{\Psi} \right)  \right) \right) = \sum_{k=1}^N  \uruleA_{A} \left( P_x^A ,  \text{Tr}_C \left( \uruleA_{AC} \left( P_k^C, \rho_{\Psi} \right)  \right) \right) \, .
        \label{eq: return step 4}
    \end{align}
    Using Eq.\ \eqref{eq: reason for psi vectors}, we can simplify the right-hand side of Eq.\ \eqref{eq: return step 4} and eliminate the ancilla system $C$ which was introduced solely to rewrite the expression as per Eqs.\ \eqref{eq: return step 2}–\eqref{eq: return step 4},
    \begin{align} 
        \sum_{k=1}^N  \uruleA_{A} \left( P_x^A ,  \text{Tr}_C \left( \uruleA_{AC} \left( P_k^C, \rho_{\Psi} \right)  \right) \right) & 
        = \sum_{k=1}^N  \uruleA_{A} \left( P_x^A, \mu_k \kb{s_k}{s_k} \right) 
        = \sum_{i=1}^N p_i  \uruleA_{A} \left( P_x^A, \sigma_{A,i} \right) \nonumber \\
        & = \sum_{i=1}^N p_i  \uruleA_{A} \left( P_x^A, \text{Tr}_B \left( \uruleA_{AB} \left( P_y^B, \rho_i \right)  \right) \right)    \, , \label{eq: returns step 5}
    \end{align}
    recalling that $\mu_i \kb{s_k}{s_k} =p_i \sigma_{A,i} $ and 1-homogeneity for the second step, and Eq.\ \eqref{eq: renaming states phi} for the third.
    Combining the chain of equalities from \eqref{eq: uruleA with si factors} to \eqref{eq: returns step 5}, we obtain the following identity of sub-normalised density matrices on $\Hs_A$:   
    \begin{equation} \label{eq: endgame identity 1}
        \uruleA_{A} \left( P_x^A , \text{Tr}_B \left( \uruleA_{AB} \left( P_y^B, \rho \right) \right)\right) = \sum_{i=1}^N p_i  \uruleA_{A} \left( P_x^A, \text{Tr}_B \left( \uruleA_{AB} \left( P_y^B, \rho_i \right)  \right) \right) \, .
    \end{equation}
    We have thus pulled the summation $\sum_{i=1}^N p_i$ in Eq.\ \eqref{eq: mid step} outside of the \emph{single-system} rule $\urule_A$, i.e. Eq.\ \eqref{eq: mid step 2} holds. In the final part of the proof, we show that Eq.\ \eqref{eq: endgame identity 1} implies convex-linearity of the \emph{multi-partite} rule $\urule_{AB}$.
    
    \paragraph{Part III.} Eq.\ \eqref{eq: endgame identity 1} establishes an equality between valid states of subsystem $\Hs_A$. Consequently, these states must assign equal probabilities to any measurement outcome on that subsystem, say $P_z^A$,
    \begin{equation} \label{eq: endgame identity local outcome}
        \text{Tr} \left( P_z^A \otimes \id_B  \uruleA_{AB} \left( P_x^A , \uruleA_{AB} \left( P_y^B, \rho \right) \right) \right) = \sum_i p_i \text{Tr} \left( P_z^A \otimes \id_B \uruleA_{AB} \left( P_x^A, \uruleA_{AB} \left( P_y^B, \rho_i \right)  \right) \right) \, .
    \end{equation}
    Once again, we exploited self-consistency in the sense of Eq.\ \eqref{eq: single rule from composite rule} and the linearity of the trace to obtain this form for Eq.\ \eqref{eq: endgame identity local outcome}. Applying local commutativity and then local consistency (see Eq.\ \eqref{eq: MM full} to its left-hand side, we obtain
    \begin{align}
        \text{Tr} \left( P_z^A \otimes \id_B  \uruleA_{AB} \left( P_x^A , \uruleA_{AB} \left( P_y^B, \rho \right) \right) \right) & = \text{Tr} \left( P_z^A \otimes \id_B  \uruleA_{AB} \left( P_y^B , \uruleA_{AB} \left( P_x^A, \rho \right) \right) \right) \nonumber \\
        &= \text{Tr} \left( P_z^A \otimes P_y^B  \uruleA_{AB} \left( P_x^A, \rho \right)  \right) \, .
    \end{align}
    Similarly, applying these two properties to the right-hand side of \eqref{eq: endgame identity local outcome} leads to
    \begin{align}
        \sum_i p_i \text{Tr} \left( P_z^A \otimes \id_B \uruleA_{AB} \left( P_x^A, \uruleA_{AB} \left( P_y^B, \rho_i \right)  \right) \right) =& \sum_{i=1}^N p_i \text{Tr} \left( P_z^A \otimes \id_B \uruleA_{AB} \left( P_y^B, \uruleA_{AB} \left( P_x^A, \rho_i \right)  \right) \right) \nonumber \\
        =& \sum_{i=1}^N p_i \text{Tr} \left( P_z^A \otimes P_y^B  \uruleA_{AB} \left( P_x^A, \rho_i \right)  \right)  \, .
    \end{align}
    We conclude that for any locally consistent update rule, the identity
    \begin{equation}
        \text{Tr} \left( P_z^A \otimes P_y^B  \uruleA_{AB} \left( P_x^A, \rho \right)  \right) = \sum_{i=1}^N p_i \text{Tr} \left( P_z^A \otimes P_y^B  \uruleA_{AB} \left( P_x^A, \rho_i \right)  \right) \, 
    \end{equation}
    holds for arbitrary rank-1 product projectors $P_z^A \otimes P_y^B$. Since these projectors span the space of sub-normalised density matrices of the bipartite system---i.e. they contain a tomographically complete set of PVMs---the two joint must be equal
    \begin{equation}
        \uruleA_{AB} \left( P_x^A,\rho \right) =  \sum_{i=1}^N p_i \uruleA_{AB} \left( P_x^A, \rho_i \right) \, .
    \end{equation}
    Thus, any self-consistent update rule $\urule_{AB}$ must satisfy preparation indistinguishability which completes the proof of Thm. \ref{thm: SI and MM are equivalent}.
\end{proof}

\section{Summary and Discussion} \label{Sec: Discussion}

We have shown that hypothetical non-quantum instruments are incompatible with operationally valid update rules that also satisfy local consistency (Def.\ \ref{def: local consistency}). In other words, both the linearity and complete positivity of the maps describing the update of quantum states (cf. Def.\ \ref{def: preparation indistinguishability}) follow from a single natural condition: local measurements of the observables $\{P_x^A\}_x$ and $\{P_y^B\}_y$ on subsystems $A$ and $B$, respectively, must lead to the same \textit{joint} probability distribution as a measurement of the product observable $\{P_x^A \otimes P_y^B\}_{x,y}$ performed on the composite system $AB$. 

This result, stated in Thm. \ref{thm: SI and MM are equivalent}, has been obtained within the framework of generalised state-update theories (GUTs) \cite{fiorentino_beyond_2026}. These theories provide a natural setting to investigate the properties of systems with alternative, genuinely non-quantum post-measurement states.\ignore{operational foils differing from quantum theory only in their state-update rules. This framework is from more physical or operational assumptions, and to  study hypothetical non-quantum behaviours for sequential measurements and for .} 
Ref.\ \cite{fiorentino_beyond_2026} contains a derivation of the \Luders rule---the ``projection postulate'' of quantum theory, and it contextualises earlier approaches. Thm.\ \ref{thm: SI and MM are equivalent} extends this result by recovering the class of maps that constitute the most general operational description of quantum measurements. \ignore{Crucially, this derivation holds within a theoretical framework that genuinely accommodates non-quantum behaviors.}

Other reconstructions of quantum theory exist that seek to justify the state transformation induced by quantum measurements \cite{barrett_information_2007, kleinmann_sequences_2014, masanes_measurement_2019}. Typically, the mappings of the pre- to the post-measurement state are \textit{required} to be linear. However, by assuming preparation indistinguishability, other operationally valid state transformations are excluded from the outset. Kleinmann \cite{kleinmann_sequences_2014}, for instance, developed a formalism for sequential measurements in a wide class of generalised probabilistic theories (GPTs) that reduces strictly to convex-linear, single-system update rules when applied to the special case of quantum theory. Similarly, Masanes et al. \cite{masanes_measurement_2019} argued that quantum instruments are the only consistent update rules; however, their framework relies on preparation indistinguishability from the start, a choice that has sparked ongoing debate \cite{stacey_masanes-galley-muller_2022, galley_reply_2022, kent_measurements_2023, stacey_contradictions_2024, masanes_response_2025}. 

The linearity of measurement-induced state transformations can also be derived by applying Busch's version \cite{busch2003quantum} of Glea\-sons theorem to sequential measurements. Flatt et al.\ \cite{flatt_gleason-busch_2017} showed that state-update maps are necessarily linear if one assumes that for any sequence of generalised measurements performed on a system, there exists a single generalised measurement that is equivalent to it. Crucially, this argument requires the entire set of generalised measurements \cite{nielsen_quantum_2010}, that is, all collections $\{ M_x\}_x$ of linear and bounded operators $M_x$ satisfying the completeness relation $\sum_x M_x^{\dagger}M_x=I$. In contrast, observables in GUTs, as per axiom ($\mathsf{M}$), correspond to the strictly smaller set of projection-valued measures, or ``sharp'' measurements \cite{busch_quantum_1996}. Although generalised measurements can be introduced indirectly in GUTs via Naimark dilation \cite{naimark_about_1940}, no such extension is required to derive that update rules must be linear. 

We conclude by emphasising the generality of the GUT setting fundamental to our work. For example, the framework also accounts for update rules that violate a necessary condition in \cite{flatt_gleason-busch_2017} which requires that a sequence of measurements can be treated as a \textit{single} measurement in its own right. The violation occurs, for example, for non-collapsing measurements \eqref{eq: passive rule composite systems}, where single and sequential measurements are operationally distinct \cite{fiorentino_quantum_2023}. Nevertheless, the associated state-update behavior is well-defined and consistent with the principles of self-consistency (A3) and no-signaling (A4).

\subsection*{Acknowledgements} The authors are grateful for support through the Leverhulme Trust (grant grant RPG-2024-201). This paper has been produced without any assistance from LLMs.

\appendix

\section{Mathematical formulation of generalised update rules} \label{Appendix: formal definition update rule}

A \textit{generalised state-update rule}  $\urule$ must satisfy the six requirements A1-6 described 

in Sec.~\ref{Sec: generalised update rules}. In this Appendix, we will justify and formally define these requirements,  
in line with Ref. \cite{fiorentino_beyond_2026} where they have been introduced.

In the following, any statement made about local measurements performed on a subsystem $\Hs_A$, say, of a composite system $\Hs_A\otimes \Hs_B$, will apply equally to any other subsystem such as $\Hs_B$. 

Furthermore, we emphasise that any acceptable update rule must respect the Born rule 
for outcome probabilities (cf.\ Postulate ($\mathsf{B}$) in Sec.~\ref{Sec: generalised update rules}), as it is assumed to hold for all GUTs. According to Eq.\ \eqref{eq: consistency with Born rule}, this condition means that the trace of the sub-normalised post-measurement state must result in the outcome probability given by the Born rule:
\begin{equation} \tag{\ref*{eq: consistency with Born rule}}
    \text{Tr} \left[ \uruleA_{AB} \left( P_x^A , \rho_{AB} \right) \right] = \text{Tr}\left[ P_x^A   \, \text{Tr}_B \left( \rho_{AB} \right) \right] \, .
\end{equation}

Finally, we wish to concatenate state updates without repeatedly renormalising post-measurement states. This can be achieved by assuming update rules to be \textit{1-homogeneous} over states (cf.  Eq.\ \eqref{eq: 1-homogeneity}), i.e.\ we must have 
\begin{equation} \tag{\ref*{eq: 1-homogeneity}}
    \uruleA_{AB}  \left( P_x^A, \lambda \, \rho_{AB} \right) = \lambda \, \uruleA_{AB} \left( P_x^A, \rho_{AB} \right)\,, \quad \lambda \in \left[0,1 \right] \,,
\end{equation}
for all $\rho_{AB} \in \bar{\mathcal{S}}(\Hs_A \otimes \Hs_B)$  and $P_x^A\in\mathcal{P}(\Hs_A)$. Consequently, the operator $\uruleA_{AB} \left( P_y, \uruleA_{AB} \left( P_x, \rho_{AB} \right) \right)$ represents the sub-normalised state of the composite system $\Hs_A\otimes \Hs_B$ after a time-ordered sequence of two measurements with outcomes $P_x$ followed by $P_y$ (these projectors may relate to measurements performed on the same subsystem or on different subsystems). The assumption of 1-homogeneity does not restrict the measurement behaviours allowed in the framework. In fact, any non-homogeneous map $\bar{\urule}_A$ (for simplicity, we consider a single-system map) that is consistent with Born's rule and satisfies completeness (A2) and context-independence (A1)---that is, using \eqref{eq: consistency with Born rule} and \eqref{eq: completeness & context-independence} below, it holds that $\bar{\urule}_A (P_x, \rho_A)=\text{Tr}(P_x \rho_A) \rho_{A_x}$, where $\rho_A,  \in \bar{\mathcal{S}}(\Hs_A)$ and $\rho_{A,x} \in \mathcal{S}(\Hs_A)$ is the normalised post-measurement state---can be converted into a 1-homogeneous map $\urule_A$ consistent with Born's rule and A1-2 in the following way: $\urule_A (P_x, \rho_A)= \text{Tr}(\rho) \cdot \bar{\urule}_A (P_x, \rho_A/\text{Tr}(\rho_A))$.

Let us now turn to the six foundational operational requirements A1–6 introduced in Sec.~\ref{Sec: generalised update rules}. The first three conditions do not explicitly depend on the composite structure of the system. First, \textit{completeness} (A1) asserts that every measurement procedure specifies a unique post-measurement state. Second, \textit{context-independence} (A2) introduces a form of non-contextuality \cite{kochen_problem_1967} inherent to quantum theory: all operationally equivalent experimental runs (i.e.\ involving the same initial state and the same measurement outcome) yield identical post-measurement states. Consequently, the unique post-measurement state is fully determined by the observed outcome and the pre-measurement state alone. Together, completeness and context-independence determine the co-domain and the domain of the update rule $\uruleA_{AB}$ for a composite system, respectively.
\begin{description}
    \item[\textbf{(A1-A2)}] \textbf{Completeness} $\&$ \textbf{context-independence} A complete and context-independent update rule maps any combination of a (local) outcome, $P_x^A\in\mathcal{P}(\Hs_A)$, and a sub-normalised state, $\rho_{AB} \in \bar{\mathcal{S}}(\Hs_A \otimes \Hs_B)$, to another sub-normalised state,
    \begin{equation} \label{eq: completeness & context-independence}
    \uruleA_{AB}: \mathcal{P}(\Hs_A) \times \bar{\mathcal{S}}(\Hs_A \otimes \Hs_B) \to \bar{\mathcal{S}}(\Hs_A \otimes \Hs_B) \, .
\end{equation}
\end{description}

The third condition, \textit{local covariance} (A3), ensures consistency across different descriptions of the same measurement event. Consider first a single-system measurement described by Alice in terms of initial state $\rho$ and observed outcome $P_x$. Under a frame transformation represented by the unitary $U$, Bob describes the identical situation via the rotated state $U \rho U^{\dagger}$ and the outcome $U P_x U^{\dagger}$. Local covariance asserts that their respective post-measurement states remain related by $U$, guaranteeing consistent predictions for subsequent measurements. In other words, we impose that  applying a unitary $U$ after measuring an observable $\{ P_x \}_x$ is operationally equivalent to applying $U$ prior to measuring the rotated observable $\{ UP_x U^{\dagger} \}_x$. This covariance must extend to the more general case of a local measurement performed on part of a composite system: applying a local product unitary $U_A \otimes U_B$ after measuring subsystem $\Hs_A$ with outcome $P_x^A$ yields the exact same joint post-measurement state as applying $U_A \otimes U_B$ before measuring $\Hs_A$ with rotated outcome $U_A P_x^A U_A^{\dagger}$. Product unitaries of the form $U_A \otimes U_B$ define reference frame changes that preserve the composite structure of $\Hs_A \otimes \Hs_B$.
\begin{description}
    \item[\textbf{(A3)}] \textbf{Local covariance} For all measurement outcomes $P_x^A\in\mathcal{P}(\Hs_A)$, states $\rho_{AB} \in \bar{\mathcal{S}}(\Hs_A \otimes \Hs_B)$ of the joint system, and local transformations $U_A \in \mathcal{U}(\Hs_A)$ and $U_B \in \mathcal{U}(\Hs_B)$, we must have
    \begin{equation} \label{eq: unitary invariance}
        \uruleA_{AB} \left( U_A P_x^AU_A^{\dagger}, U_A\otimes U_B \rho_{AB} U_A^{\dagger} \otimes U_B^{\dagger} \right) =\left(U_A \otimes U_B  \right) \left(\uruleA_{AB} \left( P_x^A, \rho_{AB} \right)  \right) \left(U_A^{\dagger} \otimes U_B^{\dagger}  \right) \, .
    \end{equation}
\end{description}

The remaining assumptions leverage the composite structure of the system. \textit{Self-consistency} (A4) requires that the assigned post-measurement states does not depend on whether or not the probed system is regarded as part of a larger composite system. Essentially, it guarantees that the assignment of post-measurement states for composite systems happens unambiguously. Mathematically, this requires that the post-measurement state of any system can also be obtained by applying the update rule to a larger system containing it and tracing out the irrelevant subsystems.

\begin{description}
    \item[\textbf{(A4)}] \textbf{Self-consistency} Suppose that the system with label $B$ is, in fact, a composite system, i.e.\ $\Hs_B = \Hs_{B^{\prime}} \otimes \Hs_{B^{\prime \prime}}$, hence the update rule can be relabeled as $\uruleA_{AB}=\uruleA_{AB^{\prime}B^{\prime \prime}}$. For all $\Hs_{B^{\prime \prime}}$, joint states $\rho_{AB^{\prime}B^{\prime \prime}} \in \bar{\mathcal{S}}(\Hs_{A} \otimes \Hs_{B^{\prime}} \otimes \Hs_{B^{\prime \prime}})$ and measurement outcomes $P_x \in \mathcal{P}(\Hs_A)$, we must have
    \begin{equation} \label{eq: self-consistency}
        \text{Tr}_{B^{\prime \prime}} \left[ \uruleA_{AB^{\prime}B^{\prime \prime}} \left( P_x^A, \rho_{AB^{\prime}B^{\prime \prime}} \right) \right] = \uruleA_{AB^{\prime}} \left( P_x^A, \text{Tr}_{B^{\prime \prime}} \left( \rho_{AB^{\prime}B^{\prime \prime}} \right) \right)  \, .
    \end{equation}
\end{description}
The relation in Eq.\ \eqref{eq: single rule from composite rule}, which expresses the single-system rule $\uruleA_A$ in terms of the more general compo\-site-system rule $\uruleA_{AB}$, is a direct consequence of self-consistency.

Any valid update rule must also respect the (quantum) \textit{no-signalling} principle (A5), which prevents space-like separated parties from transmitting information via local measurements alone.
Formally, unconditional measurements (where no specific outcome is selected) must not alter the reduced state of unmeasured, possibly distant subsystems. 
\begin{description}
    \item[\textbf{(A5)}] \textbf{No-signalling} For all joint states $\rho_{AB} \in \bar{\mathcal{S}}(\Hs_{A} \otimes \Hs_B )$ and all local observables $\{ P_x^A \}_x$ on $\Hs_A$, we must have
    \begin{equation} \label{eq: no-signalling}
        \sum_x \text{Tr}_A \left[ \uruleA_{AB} \left( P_x^A, \rho_{AB} \right) \right] = \text{Tr}_A \left( \rho_{AB} \right) \, .
    \end{equation}
\end{description}

Finally, we assume \textit{local commutativity} (A6): fixing the outcomes of measurements performed on different subsystems, the order in which these measurements are performed does not matter. As with no-signalling, local commutativity is physically motivated by special relativity. For local measurements on two space-like separated subsystems yielding outcomes $P_x^A$ and $P_y^B$, the time-ordering of the two measurement-events is observer-dependent. We therefore require that the same post-measurement joint state is obtained irrespective of whether $P_x^A$ or $P_y^B$ is considered to be measured first. This condition further guarantees that the joint post-measurement state is unambiguously defined when $P_x^A$ and $P_y^B$ are measured simultaneously.
\begin{description}
    \item[(A6)] \textbf{Local commutativity} For all measurement outcomes $P_x^A\in \mathcal{P}(\Hs_A)$, $P_y^B\in \mathcal{P}(\Hs_B)$ and joint states $\rho_{AB} \in \bar{\mathcal{S}}(\Hs_{A} \otimes \Hs_B )$, we must have
    \begin{equation} \label{eq: local commutativity}
        \uruleA_{AB} \left( P_x^A, \uruleA_{AB} \left( P_y^B, \rho_{AB} \right) \right) = \uruleA_{AB} \left( P_y^B, \uruleA_{AB} \left( P_x^A, \rho_{AB} \right) \right) \, . 
    \end{equation}
\end{description}

We can now formally define a generalised state-update rule as follows:

\begin{defn} \label{def: update rule}
   A \emph{generalised state-update rule} $\uruleA$ is a set of functions $\{ \uruleA_{AB} \}$---where each function $\uruleA_{AB}$ is associated with a pair of Hilbert spaces $\Hs_A$ and $\Hs_B$---satisfying the following properties: (\textit{i}) consistency with the Born rule (Eq.\ \eqref{eq: consistency with Born rule}); (\textit{ii}) 1-homogeneity (Eq.\ \eqref{eq: 1-homogeneity}); and (\textit{iii}) assumptions A1-A6 (Eqs.\ \eqref{eq: completeness & context-independence}-\eqref{eq: local commutativity}), e.g.\ $\uruleA_{AB}: \mathcal{P}(\Hs_A) \times \bar{\mathcal{S}}(\Hs_A \otimes \Hs_B) \to \bar{\mathcal{S}}(\Hs_A \otimes \Hs_B)$ etc.
\end{defn}

This leads directly to the definition of a generalised state-update theory:
\begin{defn} \label{def: AMT}
A \emph{Generalised state-Update Theory} (GUT) is defined by the quantum postulates for states ($\mathsf{S}$), time evolution ($\mathsf{T}$), system composition ($\mathsf{C}$), observables ($\mathsf{O}$), outcome probabilities ($\mathsf{B}$), and by a generalised state-update rule $\uruleA$ assigning post-measurement states. 
\end{defn}

\printbibliography[heading=bibintoc]



\end{document}